\documentclass[twocolumn,twoside,superscriptaddress,nofootinbib,amsmath,amssymb,aps,prb,floatfix]{revtex4-2}

\usepackage{graphicx}
\usepackage{dcolumn}
\usepackage{bm}
\usepackage{xcolor}
\usepackage{nicefrac}
\usepackage{microtype}
\usepackage[normalem]{ulem}
\makeatletter
\def\tagform@#1{(\textcolor{magenta}{#1})}
\makeatother
\usepackage[colorlinks=true,linkcolor=magenta,citecolor=magenta,urlcolor=magenta]{hyperref}

\newcommand{\tr}{{\rm tr}}

\makeatletter
\renewcommand\paragraph{\@startsection{paragraph}{4}{\parindent}{1.0ex plus 0.4ex minus 0.2ex}{-0.5em}{\normalfont\normalsize\itshape}}
\makeatother

\begin{document}

\title{\color{teal}Functional Dimensional Regularization for $O(N)\times O(2)$ Models}

\author{C. A. S\'anchez-Villalobos}
\email{carlos.sanchez@fcien.edu.uy}
\affiliation{Instituto de F\'isica, Facultad de Ciencias, Universidad de la Rep\'ublica, Igu\'a 4225, 11400, Montevideo, Uruguay}

\author{A. Codello}
\email{alessandro.codello@unive.it}
\affiliation{DSMN, Ca' Foscari University of Venice, Via Torino 155, 30172 - Venice, Italy}
\affiliation{IFFI, Facultad de Ingenier\'ia, Universidad de la Rep\'ublica, J.~H.~y Reissig 565, 11000 Montevideo, Uruguay}

\date{\today}

\begin{abstract}
We apply Functional Dimensional Regularization (FDR) to Ginzburg-Landau models with $O(N)\times O(2)$ symmetry, a non-trivial
testing ground in which the relevant information is not contained only in the critical exponents. The critical number of
field components $N$ that separates first- and second-order transitions has been the subject of a long-standing debate that has proven difficult to resolve using the available methods.
Using the leading order of the derivative expansion (LPA), we estimate that in $d=3$ the transition is first order for $N_c^-<N<N_c^+$, with $N_c^-=2.00$ and $N_c^+=6.06$. Furthermore, we determine $N_c^H = 1.46$, the value below which the leading critical exponents are those of the $O(2N)$ universality class.
Our values of $N_c^+$ and $N_c^H$ agree with the six-loop $\varepsilon$-expansion and with the non-perturbative renormalization group at second order of the derivative expansion, while $N_c^-$ is close to its six-loop value.
FDR places the physically relevant cases $N=2,3$ in the first-order region already at LPA.
We also compute the exponents $\nu$, $\omega_1$ and $\omega_2$ of the critical fixed point as functions of $N$
and the curve $N_c^+(d)$ for $3\le d\le4$, and we study the large-$N$ limit of the flow. Reproducing state-of-the-art values shows that FDR captures critical properties beyond the spectrum and that it is a cheap and efficient tool
for multi-field problems.
\end{abstract}

\maketitle

\subsection*{\color{teal}Introduction}\vspace{-0.2cm}

Ginzburg-Landau models symmetric under $O(N)\times O(2)$ transformations have been studied for more than twenty years, largely because of a long-standing
controversy about the order of their phase transition in three dimensions around $N=2$ and $N=3$. These models describe the behavior of frustrated magnets, such as stacked triangular antiferromagnets ($N=2,3$) and helimagnets ($N=2$). In these materials a transition is
observed and power laws are measured, but the exponents are not universal and fall into two distinct groups~\cite{Delamotte:2003dw}.
Theoretical explanations are contradictory: some studies favor a second-order transition~\cite{Pelissetto:2000ne,Calabrese:2002af,Calabrese:2003ib,Calabrese:2004nt,Nagano:2019lce}, while others indicate a first-order one~\cite{Delamotte:2003dw,Tissier:2003xy,ngo2008stacked,ngo2008phase,delamotte2016functional,Yabunaka:2016lpa,Yabunaka:2024gfp,CalabreseParruccini5loop,Kompaniets:2019xez,Sanchez-Villalobos:2024vmd,reehorst2025bootstrapping}. In this work we focus on this theoretical aspect of the problem.

 In the $(d,N)$ plane the first- and second-order regions are separated by the curves $N_c^+(d)$ and $N_c^-(d)$
(see Fig.~\ref{fig:phase} below). Each second-order region is controlled by its own fixed point (FP), and the two regions therefore belong to different universality classes.
For $N>N_c^+$ the transition is governed by the chiral FP $C_+$, the one associated with frustrated magnets; at $N=N_c^+$ it collides
with the tricritical antichiral FP $C_-$ and disappears. No critical FP exists for $N_c^-<N<N_c^+$, where only the unstable
$O(2N)$ and Gaussian FPs survive. Below $N_c^-$ the anisotropy coupling changes sign and the ordered phase becomes collinear, a regime unrelated to the
magnetic materials above. A critical solenoidal FP $S_+$ and a tricritical antisolenoidal FP $S_-$ are born at $N=N_c^-$. As far as we know, the $S_+$ FP is not related to any experimental system.
At $N = N_c^H$ the $S_+$ FP exchanges stability with the $O(2N)$ FP, which is stable for $N<N_c^H$.
%Such behavior could be explained by weakly first-order transitions governed by a minimum of the RG flow rather than by a true fixed point, which produces generic pseudo-scaling with effective exponents~\cite{Tissier:2003xy,Delamotte:2003dw}.

The controversy hinges on the shape of $N_c^+(d)$ near $d=3$. The six-loop expansion in $\varepsilon=4-d$ gives
the value $N_c^+(3)=5.96(19)$~\cite{Kompaniets:2019xez}, whereas fixed-dimension expansions find a critical FP for $N=2,3$ in $d=3$ and suggest a
non-monotonic $N_c^+(d)$~\cite{Pelissetto:2000ne,Calabrese:2002af,Calabrese:2003ib,Calabrese:2004nt,Ribeca:2026ukq}. The reliability of the resummation
of these fixed-dimension series has, however, been questioned, since the corresponding fixed points do not survive a careful analysis of
the convergence of the series~\cite{Delamotte:2008fp,Delamotte:2010fd,Delamotte:2010cmp}. Recently, a ten-loop fixed-dimension expansion in the massive zero-momentum scheme was performed, and its results suggest that the FPs found at previous orders may be artifacts of the resummation, although their existence is not entirely ruled out~\cite{Ribeca:2026ukq}. Monte Carlo simulations have been found to support both scenarios~\cite{ngo2008stacked,ngo2008phase,Nagano:2019lce}. In the conformal bootstrap (CB), islands
compatible with both scenarios were initially found~\cite{Henriksson:2020fqi}, while a more recent analysis provides the rigorous lower
bound $N_c^+(3)>3.78$~\cite{reehorst2025bootstrapping}.
The non-perturbative RG (NPRG) has consistently found $N_c^+(3)\simeq5$ within the local potential approximation (LPA) and its
refinements~\cite{Delamotte:2003dw,delamotte2016functional,Yabunaka:2016lpa,Yabunaka:2024gfp}.  A truncated version of the second order of the derivative expansion (DE2) of the NPRG gives $N_c^+(3)=6.0(7)$, $N_c^-(3)=1.5(3)$ and $N_c^H(3)=1.48(9)$~\cite{Sanchez-Villalobos:2024vmd}, to be compared with $N_c^-(3)=1.970(3)$ and $N_c^H(3)=1.462(13)$ at six loops~\cite{Kompaniets:2019xez}.

In this work we apply Functional Dimensional Regularization (FDR)~\cite{BerettaCodelloRethinking,BerettaCodelloON} to these models.
In FDR the beta functionals are defined as a sum, over all critical dimensions, of the perturbative beta functionals computed in
dimensional regularization (DR). At one loop this reads
\begin{equation}
\beta^{\rm FDR}(d)=\sum_{d_c=0,2,4,\dots}\mu^{d-d_c}\,\beta^{\rm DR}(d_c)\,.
\label{eq:master}
\end{equation}
The sum produces exponential threshold functions, which make polynomial truncations converge fast and yield a flow with properties similar to those of the NPRG flows. For the $O(N)$ models FDR has proven remarkably efficient: its LPA already reproduces
state-of-the-art values of $\nu$ to two significant digits, and its DE2 is comparable to the NPRG at fourth order (DE4)~\cite{BerettaCodelloON}. FDR has also recently been applied to the Lee-Yang universality class, showing its potential for the study of the RG spectrum of non-unitary field theories~\cite{Beretta:2026fna}.

The aim of this paper is to apply FDR to a non-trivial problem and to compute quantities that go beyond the critical
exponents, in particular the critical number of field components $N_c$. Determining $N_c$ requires following the annihilation of
fixed points as $N$ and $d$ vary, and it has always been a difficult task for all the techniques discussed above: the perturbative
series are only asymptotic and must be resummed, the fixed-dimension and $\varepsilon$-expansions disagree,
the CB provides only bounds, and the NPRG needs to go beyond the LPA to obtain estimates similar to those of the other methods. The $O(N)\times O(2)$ models thus provide a
 non-trivial testing ground for any new method.
Here we show that FDR passes this test. Already at LPA, FDR gives $N_c^+$ and $N_c^H$ in agreement with both the six-loop estimates and NPRG-DE2, and $N_c^-$ close to its six-loop value.

After deriving the FDR-LPA flow equations, we check them against perturbation theory near $d=4$, describe our numerical strategy, and present
the phase diagram in $d=3$, the curve $N_c^+(d)$ and the critical exponents of $C_+$. We then give conclusions and outlook. A detailed derivation of the flow
and the large-$N$ limit are given in the End Matter.

\subsection*{\color{teal}Flow equations}\vspace{-0.2cm}

The order parameter for the model is an $N\times2$ real matrix $\Phi=(\vec\phi_1,\vec\phi_2)$, with components $\Phi_{i,a}$ ($i=1,\dots,N$, $a=1,2$), which transforms as $\Phi\to R\,\Phi\,U$ with $R\in O(N)$ and $U\in O(2)$. The Ginzburg-Landau action
\begin{equation}
S[\Phi]=\int d^dx\Big\{\tfrac12\,\partial_\mu\vec\phi_a\cdot\partial_\mu\vec\phi_a+U(\rho,\tau)\Big\}
\label{eq:action}
\end{equation}
depends on the fields only through the two independent invariants~\cite{Delamotte:2003dw}
\begin{equation}
\rho=\tfrac12(\vec\phi_1^{\,2}+\vec\phi_2^{\,2}),\quad
\tau=\tfrac12(\vec\phi_1^{\,2}-\vec\phi_2^{\,2})^2+2(\vec\phi_1\cdot\vec\phi_2)^2 .
\label{eq:invariants}
\end{equation}
The ground-state configuration of the action indicates which physical system is being studied. In particular, for frustrated magnets the ground state is the non-collinear configuration $\vec\phi_1\perp\vec\phi_2$ with $|\vec\phi_1|=|\vec\phi_2|$, in which case $\tau = 0$. This non-collinear structure corresponds to the $C_+$ FP, as we will see below. The $S_+$ FP is instead related to a collinear ground state, for which $2\rho^2-\tau=2\big[\vec\phi_1^{\,2}\vec\phi_2^{\,2}-(\vec\phi_1\cdot\vec\phi_2)^2\big]=0$, that is, $\tau = 2\rho^2$.

A global $O(N)\times O(2)$ transformation always brings a constant configuration to the perpendicular frame
$\vec\phi_1=(\varphi_1,0,0,\dots)$, $\vec\phi_2=(0,\varphi_2,0,\dots)$, in which $\rho=(\varphi_1^2+\varphi_2^2)/2$ and $\tau=(\varphi_1^2-\varphi_2^2)^2/2$~\cite{Delamotte:2003dw,Sanchez-Villalobos:2024vmd}. In this frame the $2N\times2N$ Hessian $\mathbb{U}_{(i,a),(j,b)}=\partial^2U/\partial\Phi_{i,a}\partial\Phi_{j,b}$ is block diagonal, $\mathbb{U}={\rm diag}(A_1,A_2,B_1,B_2)$ (see the End Matter). Here the $2\times2$ blocks $A_1$ and $A_2$ act on $(\Phi_{1,1},\Phi_{2,2})$ and $(\Phi_{2,1},\Phi_{1,2})$, respectively,
and $B_{1,2}=(U_\rho\pm2\sqrt{2\tau}\,U_\tau)\,\mathbb{I}_{N-2}$ act on the $2(N-2)$ components orthogonal to the plane spanned by $\vec\phi_1$ and $\vec\phi_2$.

At LPA order, Eq.~\eqref{eq:master} turns the one-loop beta functional into the heat-kernel trace of the Hessian~\cite{BerettaCodelloON}
\begin{equation}
    \beta_U=\mu^d\,\tr\,e^{-\mathbb{U}/4\pi\mu^2}.
\end{equation}
 The trace of the exponential can be performed in the perpendicular frame described above, using the relation $\tr\,e^{-A_i}=2e^{-\frac{\tr A_i}{2}}\cosh\big(\tfrac12\sqrt{(\tr A_i)^2-4\det A_i}\big)$ for the $2\times2$ blocks.
Passing to dimensionless variables and absorbing $4\pi$ into $u$ and the fields, the FDR-LPA flow reads
\begin{align}
\partial_tu&=-d\,u+(d-2)\,\rho\,u_\rho+2(d-2)\,\tau\,u_\tau\nonumber\\
&+2\,e^{-\frac{\tr A_1}{2}}\cosh\tfrac{\sqrt{\Delta_1}}{2}\nonumber\\
&+2\,e^{-(u_\rho+4\rho u_\tau)}\cosh\!\big(2\sqrt{2(2\rho^2-\tau)}\,u_\tau\big)\nonumber\\
&+2(N-2)\,e^{-u_\rho}\cosh\!\big(2\sqrt{2\tau}\,u_\tau\big),
\label{eq:flow}
\end{align}
with
\begin{align}
\tr A_1&=2u_\rho+2\rho u_{\rho\rho}+8\rho u_\tau+8\tau u_{\rho\tau}+16\rho\tau u_{\tau\tau},\nonumber\\
\Delta_1&=2\tau\left(u_{\rho\rho}+8u_\tau+8\rho u_{\rho\tau}+8\tau u_{\tau\tau}\right)^2\nonumber\\
&\quad+2(2\rho^2-\tau)\left(u_{\rho\rho}-4u_\tau-8\tau u_{\tau\tau}\right)^2 .
\label{eq:Delta1}
\end{align}
Here $u$ is the dimensionless potential, which depends on the dimensionless analogues of the invariants in Eq.~\eqref{eq:invariants}, still denoted by $\rho$ and $\tau$ for simplicity.
Since $\cosh\sqrt{x}$ is an entire function, the right-hand side of \eqref{eq:flow} is analytic in $\rho$ and $\tau$, with no $\sqrt\tau$
surviving; this is what makes polynomial truncations around either the non-collinear or the collinear configuration consistent.
We have checked Eq.~\eqref{eq:flow} against a direct numerical evaluation of $\tr\,e^{-\mathbb{U}}$ for generic potentials and
field configurations.

Equivalently, as was done in Ref.~\cite{Sanchez-Villalobos:2024vmd} for the NPRG, one can use polar coordinates in the perpendicular frame, $\varphi_1=\sqrt{2\rho}\cos\theta$ and $\varphi_2=\sqrt{2\rho}\sin\theta$,
so that $\cos2\theta=\sqrt{2\tau}/2\rho$. In these variables the flow takes the compact form
\begin{widetext}
\begin{equation}
\partial_tu=-du+(d-2)\rho u_\rho
+e^{-u_\rho}\Big[2e^{-\frac{u_{\theta\theta}}{4\rho}-\rho u_{\rho\rho}}\cosh\tfrac{\sqrt{\Delta}}{4\rho}
+2e^{\frac{\tan2\theta\,u_\theta}{2\rho}}\cosh\tfrac{\sec2\theta\,u_\theta}{2\rho}
+(N-2)\Big(e^{-\frac{\cot\theta\,u_\theta}{2\rho}}+e^{\frac{\tan\theta\,u_\theta}{2\rho}}\Big)\Big]
\label{eq:flowtheta}
\end{equation}
\end{widetext}
\noindent with $\Delta=4\big(4\rho^4u_{\rho\rho}^2-2\rho^2u_{\theta\theta}u_{\rho\rho}+(u_\theta-2\rho\,u_{\rho\theta})^2\big)+u_{\theta\theta}^2$.
 In Eq.~\eqref{eq:flowtheta} there are terms that naively diverge for $\theta =0$ and $\theta = \pi/4$. This could be problematic, especially since for frustrated magnets the ground state lies at $\theta = \pi/4$. However, as the potential is a smooth function of the fields $\varphi_1$ and $\varphi_2$ with $O(N)\times O(2)$ symmetry, it can be shown that none of these terms actually diverges.

\subsection*{\color{teal}Fixed points and critical exponents}\vspace{-0.2cm}

\begin{figure}[t]
\centering
\includegraphics[width=0.95\linewidth]{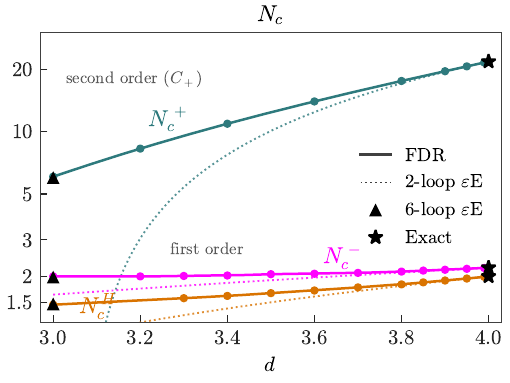}
\caption{Phase diagram: $N_c^+$, $N_c^-$ and $N_c^H$ as functions of $d$.
Solid lines: FDR-LPA for $N_c^+$ (teal), $N_c^-$ (magenta) and $N_c^H$ (amber), with computed points shown as dots.
Dotted lines of the same color: two-loop $\varepsilon$-expansion $N_c^+=21.80-23.43\,\varepsilon$, $N_c^-=2.20-0.57\,\varepsilon$, $N_c^H=2-\varepsilon$.
Triangles: six-loop $\varepsilon$-expansion values in $d=3$~\cite{Kompaniets:2019xez}. Stars: exact one-loop values at $d=4$.}
\label{fig:phase}
\end{figure}

\begin{table}[t]
\caption{Convergence of FDR-LPA in $d=3$ with the truncation order $\phi^{2n}$. Here $\nu(7)$ and $\omega_1(7)$ are the exponents of $C_+$ at $N=7$.}
\label{tab:conv}
\begin{ruledtabular}
\begin{tabular}{lcccc}
order & $N_c^+$ & $N_c^-$ & $\nu(7)$ & $\omega_1(7)$ \\
\hline
$\phi^{16}$ & 6.057 & 2.0007 & -- & -- \\
$\phi^{24}$ & 6.061 & 2.0007 & 0.7145 & 0.7625 \\
$\phi^{32}$ & 6.062 & --     & 0.7145 & 0.7635 \\
\end{tabular}
\end{ruledtabular}
\end{table}

Near $d=4$ the $d_c=4$ term of \eqref{eq:master} dominates the flow of the quartic couplings, so that FDR-LPA reproduces the one-loop
$\varepsilon$-expansion. Writing the quartic potential as
\begin{align}
U(\rho,\tau)=\frac{u}{6}\rho^2+\frac{v}{24}(\tau-2\rho^2),
\end{align}
the one-loop beta functions are
\begin{align}
\beta_u&=-\varepsilon u+\tfrac{2N+8}{3}u^2-\tfrac23(N-1)uv+\tfrac{N-1}{3}v^2,\nonumber\\
\beta_v&=-\varepsilon v+4uv+\tfrac{N-6}{3}v^2,
\end{align}
and the chiral and antichiral FPs are real only outside the window
\begin{equation}
N_c^\pm=12\pm4\sqrt6\simeq\{21.80,\;2.20\},
\end{equation}
while the anisotropic direction at the $O(2N)$ FP, $u^*=3\varepsilon/(2N+8)$, becomes marginal at $N_c^H=2$. These results are consistent with the one-loop estimates from the $\varepsilon$ expansion.  The results above are valid only at leading order in $\varepsilon$; to extend them to lower dimensions we use in parallel a field truncation and a full functional analysis in polar coordinates. We show below that our beta functionals numerically reproduce even the two-loop results for the critical lines: $N_c^+=21.80-23.43\,\varepsilon$, $N_c^-=2.20-0.57\,\varepsilon$ and $N_c^H=2-\varepsilon$~\cite{Kompaniets:2019xez}. These correspond to the $d\to4$ end-points and slopes of the three curves
in Fig.~\ref{fig:phase}, which the FDR-LPA curves approach continuously. It should be noted that the NPRG results do not reproduce the slope of the $\varepsilon$ expansion.

\subsection*{\color{teal}Strategies}\vspace{-0.2cm}
We follow two separate strategies to find scaling solutions that give equivalent results. On the one hand, we perform polynomial truncations of Eq.~\eqref{eq:flow} of order $\phi^{2n}$ around the running minimum,
whose location depends on the FP. This approach was used successfully in previous implementations of FDR~\cite{BerettaCodelloON,Beretta:2026fna}. On the other hand, for the critical fixed points we solve Eq.~\eqref{eq:flowtheta} numerically, following the same method as in Ref.~\cite{Sanchez-Villalobos:2024vmd}, where the full field dependence of the fixed point is taken into account.  In what follows, we discuss each strategy in order.

For the non-collinear FPs ($C_\pm$ and $O(2N)$) we expand around $(\rho,\tau)=(\kappa,0)$,
\begin{equation}
u=\sum_{i+2j\le n}c_{ij}\,(\rho-\kappa)^i\,\tau^j,\qquad c_{10}=0 ,
\label{eqn:trunc}
\end{equation}
while for the collinear FPs $S_\pm$ we expand around the line $\tau=2\rho^2$, in powers of $(\rho-\kappa)$ and $(2\rho^2-\tau)$,
since the expansion around $\tau=0$ does not converge for them.
The Taylor coefficients of the right-hand side are computed exactly with truncated bivariate series arithmetic, and the critical
exponents follow from the eigenvalues $\lambda_k$ of the stability matrix: for $C_+$, $\nu=-1/\lambda_1$, while $\omega_1>\omega_2$ are the two
smallest positive eigenvalues. We locate $N_c^\pm$ by continuation in $N$ down to the point where $\omega_2\to0$, and $N_c^H$ as the value
at which the anisotropy eigenvalue of the $O(2N)$ FP changes sign. As for $O(N)$~\cite{BerettaCodelloON}, the exponential threshold
functions give fast convergence (Table~\ref{tab:conv}), and order $\phi^{24}$ is sufficient for three to four significant digits.
The residual truncation uncertainty affects only the last digit quoted (e.g. $N_c^+=6.057$, $6.061$, $6.062$ at orders $\phi^{16}$, $\phi^{24}$, $\phi^{32}$).

Solving the flow equation~\eqref{eq:flowtheta} while retaining the full functional dependence is equivalent to what was done for the NPRG in Ref.~\cite{Sanchez-Villalobos:2024vmd}. This involves a finite-difference discretization of the field variables. We discretize the potential on a grid with $n_\rho$ points in $\rho$, with $\rho\in[0,\rho_{max}]$, and $n_\theta$ points in $\theta$, with $\theta\in[0,\pi/4]$. Next, the critical fixed point is found by bisection of the flow, integrated with an explicit fourth-order Runge-Kutta scheme from quartic initial conditions, and refined using an adaptive-step Newton-Raphson method. As in the field truncation, the critical exponents are then obtained from the stability matrix. The convergence of the result is verified by varying $\rho_{max}$, $n_\rho$ and $n_\theta$ until the third decimal digit of the three most relevant eigenvalues of the stability matrix is stable.

Using both approaches serves as a validation, but it also allows
us to explore their advantages and limitations. It is important to stress that both strategies yield compatible results for the critical exponents and the critical lines for $d\in[3,4]$. In particular, they coincide to all digits reported below. Differences between the two strategies appear for $d<3$. The polynomial truncation \eqref{eqn:trunc} does not converge for $d<2.9$, in contrast with the functional approach. This has already been observed for the $O(N)\times O(2)$ models within the NPRG~\cite{Delamotte:2003dw,delamotte2016functional,Yabunaka:2024gfp}. 

The main issue of the field truncation can be understood from the radius of convergence $r$ of the series~\cite{PrivateComunications}, which we can estimate because we computed high orders of the series. Let us concentrate on the $C_+$ fixed point. We find that the disk of convergence of the expansion of the fixed point includes $\rho = 0$ in $d = 3$. However, when lowering the dimension the radius shrinks rapidly, until for $d<2.9$ the field truncation is no longer meaningful. As the fixed points found from the functional analysis are not singular, this implies that the singularities related to the shrinking of $r$ lie in the complex plane. In such a situation, functional methods are required.

\begin{figure}
    \centering
    \includegraphics[width=0.95\linewidth]{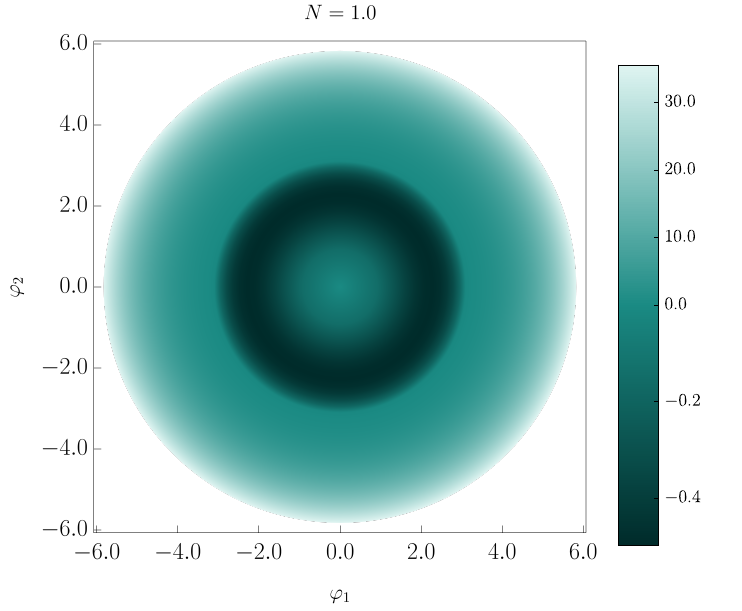}\\
\includegraphics[width=0.95\linewidth]{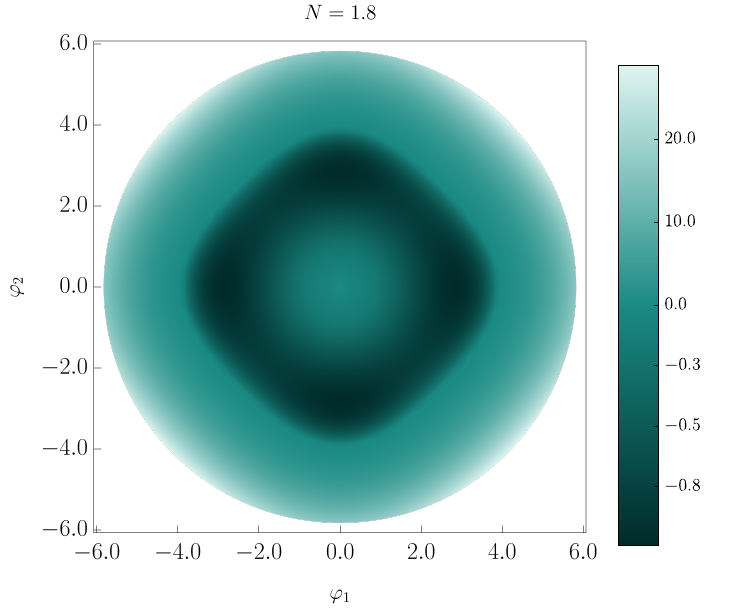}\\
\includegraphics[width=0.95\linewidth]{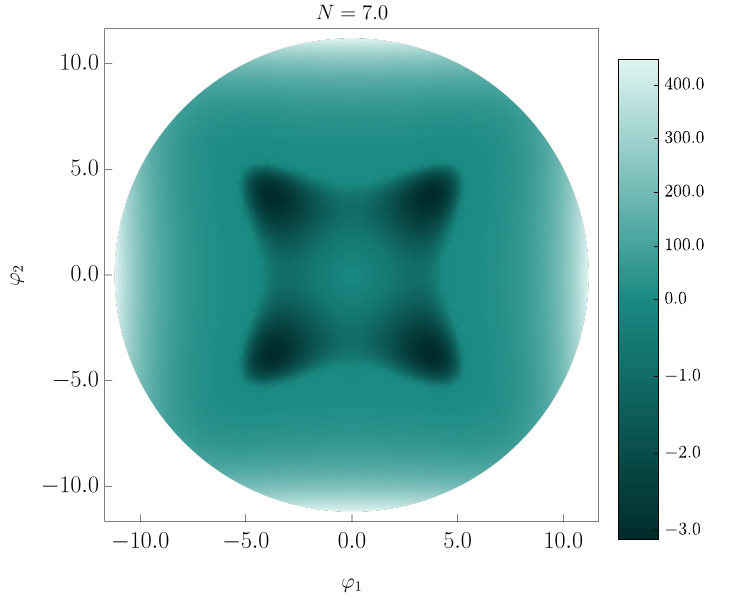}
    \caption{Critical fixed-point solutions in $d = 3$ from the functional analysis of the flow equation~\eqref{eq:flowtheta}, for $N=1.0$, $1.8$ and $7.0$ (top to bottom). The color scale uses different steps for positive and negative values.}
    \label{fig:heat-maps}
\end{figure}

The advantage of the field truncation for FDR at LPA order is that, when it converges, it is cheaper than the functional approach. The functional treatment requires the variation of three different parameters to test convergence, while the convergence of the field truncation can be tested by increasing the number of couplings. Furthermore, the field expansion allows for an analytic computation of the exponents and the critical values $N_c$ for $d\rightarrow4$. In contrast, the advantages of the functional strategy are that it can converge in lower dimensions and that it is not necessary to change the approach to study different fixed points. As explained above, the critical FP and the location of its minimum depend on $N$, so the field truncation has to change depending on $N$. This is not the case for the functional analysis: the field dependence is correctly captured for any FP, as shown in Fig.~\ref{fig:heat-maps}.

\begin{figure}[t]
\centering
\includegraphics[width=0.95\linewidth]{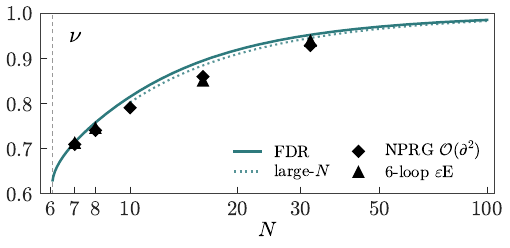}\\
\includegraphics[width=0.95\linewidth]{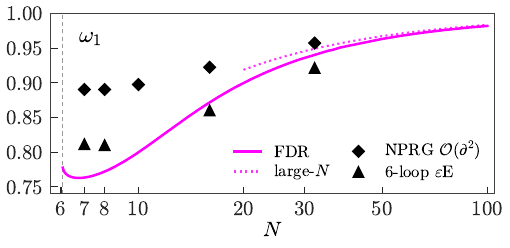}\\
\includegraphics[width=0.95\linewidth]{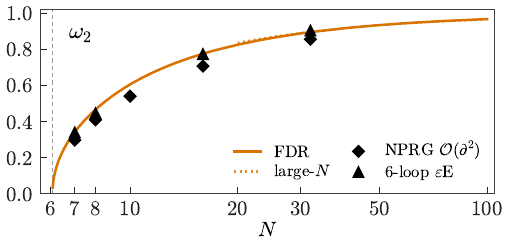}
\caption{Critical exponents $\nu$, $\omega_1$, $\omega_2$ of $C_+$ as functions of $N$ in $d=3$.
Solid lines: FDR-LPA for $\nu$ (teal), $\omega_1$ (magenta) and $\omega_2$ (amber). Dotted lines of the same color: large-$N$ expansion \eqref{eq:largeNexp}.
Triangles: six-loop $\varepsilon$-expansion~\cite{Kompaniets:2019xez}. Diamonds: NPRG-DE2~\cite{Sanchez-Villalobos:2024vmd}.
The vertical dashed line marks $N_c^+$.}
\label{fig:exp}
\end{figure}

\subsection*{\color{teal}Results}\vspace{-0.2cm}

As a first validation of our equation, we consider the unstable $O(2N)$ FP in $d = 3$. For $N=2$ we obtain the critical exponents $\nu=0.749$ and $\omega=0.730$ and the anisotropy exponent $y_v=0.123$. This reproduces
the FDR-LPA $O(4)$ exponents of Ref.~\cite{BerettaCodelloON}. For reference, we also computed 
$\nu=0.812$, $\omega=0.739$, $y_v=0.304$ for $N=3$, and $\nu=0.856$, $\omega=0.763$, $y_v=0.434$ for $N=4$.

\begin{table}[t]
\caption{Boundaries of the second-order regions in $d=3$.}
\label{tab:Nc}
\begin{ruledtabular}
\begin{tabular}{lccc}
 & $N_c^+$ & $N_c^-$ & $N_c^H$ \\
\hline
FDR-LPA (this work)                 & 6.06   & 2.00     & 1.46 \\
NPRG-LPA~\cite{Yabunaka:2024gfp}    & 4.7    & --       & --   \\
NPRG-LPA$'$~\cite{Yabunaka:2024gfp} & 5.3    & --       & --   \\
NPRG-DE2~\cite{Sanchez-Villalobos:2024vmd} & 6.0(7) & 1.5(3) & 1.48(9) \\
5-loop $\varepsilon$~\cite{CalabreseParruccini5loop} & 6.1(6) & -- & -- \\
6-loop $\varepsilon$~\cite{Kompaniets:2019xez} & 5.96(19) & 1.970(3) & 1.462(13) \\
CB bound~\cite{reehorst2025bootstrapping} & $>3.78$ & -- & -- \\
\end{tabular}
\end{ruledtabular}
\end{table}

Our results for the critical number of fields in $d = 3$ are collected in Table~\ref{tab:Nc}, together with previous estimates from the literature. FDR-LPA gives
\begin{equation}
N_c^+=6.06,\qquad N_c^-=2.00,\qquad N_c^H=1.46 .
\end{equation}
Both $N_c^+$ and $N_c^H$ agree with the six-loop $\varepsilon$-expansion and with NPRG-DE2, while $N_c^-$ is close to the six-loop value
$1.970$ but lies outside the DE2 interval $1.5(3)$. The comparison with the NPRG-LPA is instructive: with the Litim regulator, the same
truncations give $N_c^+(3)=4.73$, in agreement with the value $N_c^+(3)\simeq4.7$ found in the literature both with field expansions and
with the full functional potential~\cite{delamotte2016functional,Yabunaka:2024gfp}. FDR at LPA thus already captures ingredients that the NPRG includes only at DE2. Both FDR-LPA and NPRG-DE2 place $N=2,3$ below $N_c^+$,
and the transition is therefore predicted to be first order for the physically relevant cases.

\begin{figure}[t]
\centering
\includegraphics[width=0.95\linewidth]{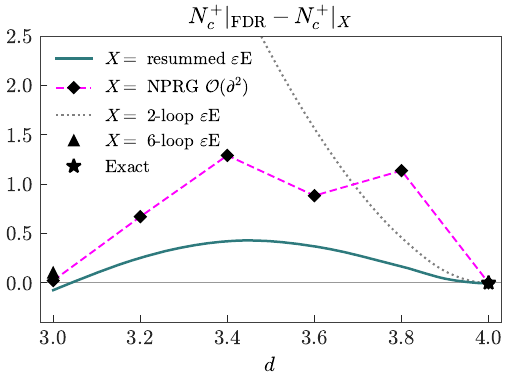}
\caption{Difference $N_c^{+}|_{\rm FDR}-N_c^{+}|_X$ between FDR-LPA and other approaches $X$:
the resummed five-loop $\varepsilon$-expansion of Calabrese and Parruccini~\cite{CalabreseParruccini5loop} (teal solid),
NPRG-DE2~\cite{Sanchez-Villalobos:2024vmd} (magenta, diamonds), the two-loop $\varepsilon$-expansion (gray dotted) and the six-loop value in $d=3$~\cite{Kompaniets:2019xez} (triangle).
All approaches coincide at $d=4$ (star).}
\label{fig:Ncd}
\end{figure}

Between $d=3$ and $d=4$ we find that $N_c^+(d)$ is monotonic (Table~\ref{tab:Ncd}) and shows no sign of the non-monotonic behavior suggested
by fixed-dimension expansions. As Fig.~\ref{fig:Ncd} shows, it stays close to the resummed five-loop $\varepsilon$-expansion~\cite{CalabreseParruccini5loop} and to NPRG-DE2 over the
whole range, whereas the NPRG-LPA (Table~\ref{tab:Ncd}) falls well below them as $d\to3$.

\begin{table}[t]
\caption{$N_c^+(d)$ from FDR-LPA (order $\phi^{12}$; $\phi^{32}$ at $d=3$) and NPRG-LPA with the Litim regulator.}
\label{tab:Ncd}
\begin{ruledtabular}
\begin{tabular}{lccccc}
$d$ & 3.99 & 3.75 & 3.5 & 3.25 & 3 \\
\hline
FDR-LPA   & 21.56 & 16.60 & 12.39 & 8.90 & 6.06 \\
NPRG-LPA  & 21.45 & --    & 10.05 & 6.88 & 4.73 \\
\end{tabular}
\end{ruledtabular}
\end{table}

\begin{table*}[t]
\caption{Critical exponents of the chiral FP $C_+$ in $d=3$: FDR-LPA (FDR; this work, order $\phi^{24}$, $\eta=0$) compared with the NPRG at
LPA (LPA) and DE2 (DE2)~\cite{Sanchez-Villalobos:2024vmd} and with the resummed six-loop $\varepsilon$-expansion~\cite{Kompaniets:2019xez}, as collected in
Ref.~\cite{Sanchez-Villalobos:2024vmd}. For $N=6<N_c^+$ FDR-LPA has no chiral FP. Additional FDR-LPA values: $(\nu,\omega_1,\omega_2)=(0.852,0.828,0.687)$
at $N=12$, $(0.920,0.900,0.827)$ at $N=20$, $(0.971,0.963,0.936)$ at $N=50$ and $(0.986,0.982,0.969)$ at $N=100$.}
\label{tab:exp}
{\small\setlength{\tabcolsep}{3pt}
\begin{ruledtabular}
\begin{tabular}{c|cccc|cccc|cccc}
 & \multicolumn{4}{c|}{$\nu$} & \multicolumn{4}{c|}{$\omega_1$} & \multicolumn{4}{c}{$\omega_2$}\\
$N$ & FDR & LPA & DE2 & 6-loop & FDR & LPA & DE2 & 6-loop & FDR & LPA & DE2 & 6-loop\\
\hline
7  & 0.715 & 0.80 & 0.71(5) & 0.713(8)  & 0.763 & 0.85  & 0.89(2)  & 0.812(13) & 0.343 & 0.56 & 0.30(12) & 0.34(2)\\
8  & 0.758 & 0.83 & 0.74(5) & 0.745(11) & 0.772 & 0.87  & 0.89(1)  & 0.81(4)   & 0.467 & 0.63 & 0.41(11) & 0.447(15)\\
10 & 0.816 & 0.87 & 0.79(4) & --        & 0.800 & 0.892 & 0.897(3) & --        & 0.607 & 0.73 & 0.54(9)  & --\\
16 & 0.896 & 0.92 & 0.86(3) & 0.850(16) & 0.872 & 0.934 & 0.922(3) & 0.860(3)  & 0.777 & 0.84 & 0.71(7)  & 0.771(6)\\
32 & 0.953 & 0.96 & 0.93(2) & 0.940(17) & 0.941 & 0.968 & 0.958(5) & 0.921(10) & 0.897 & 0.93 & 0.86(4)  & 0.909(7)\\
\end{tabular}
\end{ruledtabular}}
\end{table*}

 In Fig.~\ref{fig:exp} we show $\nu$, $\omega_1$ and $\omega_2$ at $C_+$ for $N>N_c^+$. As $N\to N_c^+$, $\omega_2$ vanishes
as $\sqrt{N-N_c^+}$, as expected for a fold collision with $C_-$, while $\omega_1$ stays finite with a shallow minimum around $N\simeq7$.
Table~\ref{tab:exp} compares these values with the NPRG at LPA and DE2 and with the six-loop $\varepsilon$-expansion. For $\nu$ and $\omega_2$
FDR-LPA is systematically closer to the six-loop and NPRG-DE2 values than the NPRG-LPA. For $\omega_1$ the FDR-LPA value lies between the six-loop and NPRG-DE2 estimates for $N\gtrsim16$, but falls below both closer to $N_c^+$, which makes it a natural target for DE2.

\subsection*{\color{teal}Conclusions and outlook}\vspace{-0.2cm}
We have applied FDR to $O(N)\times O(2)$ models, using them as a non-trivial testing ground in which the main target is not
a critical exponent but the critical number of field components $N_c$. At leading order of the derivative expansion, FDR reproduces the six-loop and NPRG-DE2 values of $N_c^+$ and $N_c^H$
in $d=3$ and comes close to the six-loop value of $N_c^-$, whereas the standard NPRG-LPA misses $N_c^+$ by about 20\%. Our results
therefore support a first-order transition for $N=2,3$ in $d=3$.

The outcome is very good:  we reproduce state-of-the-art results for the
boundaries of the second-order regions. The fact that the LPA of FDR already lands on, or close to, the six-loop values of these critical boundaries,
where the NPRG needs the second order of the derivative expansion, mirrors what was found for the $O(N)$ models~\cite{BerettaCodelloON}.
It suggests that the exponential threshold functions generated by summing over all critical dimensions capture an important part of
the physics that, in other schemes, is only recovered at higher orders. Crucially, this shows that FDR captures not only the
spectrum of critical exponents but also other critical properties, such as the location of fixed-point annihilations that control the
order of the transition.

There are several natural next steps to be taken in the study of these models. The first is to extend the derivative expansion to next-to-leading order, which gives access to $\eta$ and to controlled error bars along the lines of Ref.~\cite{balog2019convergence}. This would
also clarify the residual discrepancy in $\omega_1$ close to $N_c^+$ and the value of $N_c^-$. The second is to include the two-loop terms in Eq.~\eqref{eq:master},
which would test the robustness of the scheme and explore the limitations of the one-loop equation.

Another direction that can be explored is to take advantage of the simplicity of \eqref{eq:master} and extend the study to $O(N)\times O(M)$ models with $M>2$, where more
invariants enter, and to other multi-component models with competing orders. More generally,
our results make FDR a strong candidate for tackling complex multi-field problems in a cheap and light way: an LPA analysis, which
requires only the Hessian of the potential, can map the fixed-point structure and the critical boundaries
of a model and identify the regions of interest, before focusing on them with heavier approaches.

\par\vspace{0.5cm}
{\centering\textbf{\color{teal}Acknowledgments}\par}
\vspace{0.15cm}
We thank P.~Beretta, B.~Delamotte and N.~Wschebor for useful discussions and feedback. A.C. acknowledges financial support from the CSIC grant I+D-2022-22520220100174UD. C.A.S.-V. acknowledges the support of the Programa de Desarrollo de las Ciencias B\'asicas (PEDECIBA) and of grant No.~FIH\_X\_2025\_1\_190317 of the Agencia Nacional de Investigaci\'on e Innovaci\'on. The authors acknowledge the use of Opus 5.5 and DeepSeek to assist with the coding and writing of this work.

% End Matter
\onecolumngrid
\vspace{1.4cm}
\begin{center}\textbf{END MATTER}\end{center}
\vspace{-0.7cm}
\subsection*{\color{teal}Derivation of $\beta_U$}\vspace{-0.2cm}

Writing $\varphi_{i,a}\equiv\Phi_{i,a}$ for the field components, with $a$ taken modulo 2 ($\varphi_{i,3}\equiv\varphi_{i,1}$), the first derivatives of the potential are
\begin{equation}
U_{(i,a)}=\varphi_{i,a}U_\rho+U_\tau\big[2(-1)^{a+1}\varphi_{i,a}(\vec\phi_1^{\,2}-\vec\phi_2^{\,2})+4\varphi_{i,a+1}(\vec\phi_1\cdot\vec\phi_2)\big].
\end{equation}
For orthogonal fields ($\vec\phi_1\cdot\vec\phi_2=0$, $\vec\phi_1^{\,2}-\vec\phi_2^{\,2}=\sqrt{2\tau}$), the second derivatives are
\begin{align}
U_{(i,a)(j,b)}&=\delta_{ij}\delta_{ab}\big[U_\rho+2(-1)^{a+1}\sqrt{2\tau}\,U_\tau\big]+\varphi_{i,a}\varphi_{j,b}U_{\rho\rho}+4\varphi_{i,a+1}\varphi_{j,b+1}U_\tau\nonumber\\
&\quad+2\sqrt{2\tau}\big[(-1)^{a+1}+(-1)^{b+1}\big]\varphi_{i,a}\varphi_{j,b}U_{\rho\tau}+(-1)^{a+b}\varphi_{i,a}\varphi_{j,b}\big(8\tau U_{\tau\tau}+4U_\tau\big).
\end{align}
In the perpendicular frame the Hessian splits into the blocks $A_1$, $A_2$, $B_1$ and $B_2$. The first block is
\begin{equation}
A_1=\begin{pmatrix}
U_\rho+2\sqrt{2\tau}\,U_\tau+K_+\varphi_1^2 & L\,\varphi_1\varphi_2\\
L\,\varphi_1\varphi_2 & U_\rho-2\sqrt{2\tau}\,U_\tau+K_-\varphi_2^2
\end{pmatrix},\qquad
\begin{aligned}
K_\pm&=U_{\rho\rho}\pm4\sqrt{2\tau}\,U_{\rho\tau}+8\tau U_{\tau\tau}+4U_\tau,\\
L&=U_{\rho\rho}-8\tau U_{\tau\tau}-4U_\tau,
\end{aligned}
\end{equation}
and the remaining ones are
\begin{equation}
A_2=\begin{pmatrix}
U_\rho+4\rho U_\tau & 4U_\tau\varphi_1\varphi_2\\
4U_\tau\varphi_1\varphi_2 & U_\rho+4\rho U_\tau
\end{pmatrix},\qquad
B_{1,2}=\big(U_\rho\pm2\sqrt{2\tau}U_\tau\big)\mathbb{I}_{N-2}.
\end{equation}
Here we used $\varphi_1^2+\varphi_2^2=2\rho$, $\varphi_1^2-\varphi_2^2=\sqrt{2\tau}$ and $\varphi_1^2\varphi_2^2=(2\rho^2-\tau)/2$. The traces and determinants of the $2\times2$ blocks are
\begin{align}
\tr A_1&=2U_\rho+2\rho U_{\rho\rho}+8\rho U_\tau+8\tau U_{\rho\tau}+16\rho\tau U_{\tau\tau},\nonumber\\
\det A_1&=U_\rho^2+U_\rho\left(2\rho U_{\rho\rho}+8\tau U_{\rho\tau}+8\rho U_\tau+16\rho\tau U_{\tau\tau}\right)+U_\tau\left(16\rho^2U_{\rho\rho}-12\tau U_{\rho\rho}-32\rho\tau U_{\rho\tau}-32\tau^2U_{\tau\tau}\right)\nonumber\\
&\quad-24\tau U_\tau^2+16\tau(2\rho^2-\tau)\left(U_{\rho\rho}U_{\tau\tau}-U_{\rho\tau}^2\right),\nonumber\\
\tr A_2&=2(U_\rho+4\rho U_\tau),\nonumber\\
\det A_2&=(U_\rho+4\rho U_\tau)^2-8(2\rho^2-\tau)U_\tau^2 .
\end{align}
For $A_1$, $\Delta_1=(\tr A_1)^2-4\det A_1=(A_{1,11}-A_{1,22})^2+4A_{1,12}^2$ gives Eq.~\eqref{eq:Delta1}. Finally, inserting the blocks into $\beta_U=\mu^d\,\tr\,e^{-\mathbb{U}/4\pi\mu^2}$ (with $4\pi\mu^2\to\mu^2$) gives
\begin{equation}
\beta_U=2\mu^d\Big[e^{-\frac{\tr A_1}{2\mu^2}}\cosh\tfrac{\sqrt{\Delta_1}}{2\mu^2}
+e^{-\frac{U_\rho+4\rho U_\tau}{\mu^2}}\cosh\tfrac{2\sqrt{2(2\rho^2-\tau)}\,U_\tau}{\mu^2}
+(N-2)\,e^{-\frac{U_\rho}{\mu^2}}\cosh\tfrac{2\sqrt{2\tau}\,U_\tau}{\mu^2}\Big],
\end{equation}
whose dimensionless form is Eq.~\eqref{eq:flow}.

\subsection*{\color{teal}Large-$N$ limit}\vspace{-0.2cm}
Rescaling $u\to Nu$, $\rho\to N\rho$, $\tau\to N^2\tau$ and taking $N\to\infty$ in \eqref{eq:flow}, only the $2(N-2)$ transverse modes survive and
\begin{align}
\partial_tu&=-du+(d-2)\rho u_\rho+2(d-2)\tau u_\tau+2e^{-u_\rho}\cosh\!\big(2\sqrt{2\tau}\,u_\tau\big)\nonumber\\
&=-du+(d-2)\rho u_\rho+e^{-u_\rho}\Big(e^{\frac{\tan\theta\,u_\theta}{2\rho}}+e^{-\frac{\cot\theta\,u_\theta}{2\rho}}\Big),
\label{eq:LPAlargeN}
\end{align}
where the second line is the same equation in polar variables. Being a first-order PDE, \eqref{eq:LPAlargeN} can be treated analytically,
as in the NPRG case~\cite{Sanchez-Villalobos:2024vmd}.

The FDR beta functionals allow us to follow the exponents up to large $N$ and to compare them with the $1/N$ expansion~\cite{PRVlargeN,Gracey:2002nb},
\begin{equation}
\nu=1-\frac{16}{\pi^2N}-\frac{8(21\pi^2-80)}{3\pi^4N^2}+O(N^{-3}),\qquad
\omega_1=1-\frac{16}{\pi^2N}+O(N^{-2}),\qquad
\omega_2=1-\frac{32}{\pi^2N}+O(N^{-2}).
\label{eq:largeNexp}
\end{equation}
The expansion of $\nu$ is Eq.~(4.45) of Ref.~\cite{PRVlargeN} at $M=2$, while those of $\omega_{1,2}$ are from Ref.~\cite{Gracey:2002nb}
(see also Ref.~\cite{Sanchez-Villalobos:2024vmd}); the same large-$N$ exponents also govern the cubic $O(N)\times O(M)$ theory in
$d=6-\varepsilon$~\cite{Gracey:2017six}.
A fit of the FDR-LPA data for $100\le N\le400$ gives $1/N$ coefficients of about $-1.35$, $-1.70$ and $-3.08$ for $\nu$, $\omega_1$ and
$\omega_2$, against the exact values $-16/\pi^2\simeq-1.62$ and $-32/\pi^2\simeq-3.24$. Agreement at the 5--20\% level is what one
expects, since LPA is exact only at $N=\infty$ and neglects $\eta=O(1/N)$; nevertheless, the FDR curves approach the large-$N$ ones closely
already for $N\gtrsim30$ (Fig.~\ref{fig:exp}). 


\begin{thebibliography}{99}

\bibitem{Delamotte:2003dw}
B.~Delamotte, D.~Mouhanna, and M.~Tissier, \textcolor{teal}{\emph{Nonperturbative renormalization group approach to frustrated magnets}}, \href{https://doi.org/10.1103/PhysRevB.69.134413}{Phys. Rev. B \textbf{69}, 134413 (2004)}, \href{https://arxiv.org/abs/cond-mat/0309101}{arXiv:cond-mat/0309101}.

\bibitem{Pelissetto:2000ne}
A.~Pelissetto, P.~Rossi, and E.~Vicari, \textcolor{teal}{\emph{The critical behavior of frustrated spin models with noncollinear order}}, \href{https://doi.org/10.1103/PhysRevB.63.140414}{Phys. Rev. B \textbf{63}, 140414 (2001)}, \href{https://arxiv.org/abs/cond-mat/0007389}{arXiv:cond-mat/0007389}.

\bibitem{Calabrese:2002af}
P.~Calabrese, P.~Parruccini, and A.~I.~Sokolov, \textcolor{teal}{\emph{Chiral phase transitions: focus driven critical behavior in systems with planar and vector ordering}}, \href{https://doi.org/10.1103/PhysRevB.66.180403}{Phys. Rev. B \textbf{66}, 180403 (2002)}, \href{https://arxiv.org/abs/cond-mat/0205046}{arXiv:cond-mat/0205046}.

\bibitem{Calabrese:2003ib}
P.~Calabrese, P.~Parruccini, and A.~I.~Sokolov, \textcolor{teal}{\emph{Critical thermodynamics of three-dimensional chiral model for $N>3$}}, \href{https://doi.org/10.1103/PhysRevB.68.094415}{Phys. Rev. B \textbf{68}, 094415 (2003)}, \href{https://arxiv.org/abs/cond-mat/0304154}{arXiv:cond-mat/0304154}.

\bibitem{Calabrese:2004nt}
P.~Calabrese, P.~Parruccini, A.~Pelissetto, and E.~Vicari, \textcolor{teal}{\emph{Critical behavior of $O(2)\times O(N)$ symmetric models}}, \href{https://doi.org/10.1103/PhysRevB.70.174439}{Phys. Rev. B \textbf{70}, 174439 (2004)}, \href{https://arxiv.org/abs/cond-mat/0405667}{arXiv:cond-mat/0405667}.

\bibitem{Nagano:2019lce}
Y.~Nagano, K.~Uematsu, and H.~Kawamura, \textcolor{teal}{\emph{Monte Carlo study of the critical properties of noncollinear Heisenberg magnets: $O(3)\times O(2)$ universality class}}, \href{https://doi.org/10.1103/PhysRevB.100.224430}{Phys. Rev. B \textbf{100}, 224430 (2019)}, \href{https://arxiv.org/abs/1910.13112}{arXiv:1910.13112 [cond-mat.str-el]}.

\bibitem{Tissier:2003xy}
M.~Tissier, B.~Delamotte, and D.~Mouhanna, \textcolor{teal}{\emph{XY frustrated systems: continuous exponents in discontinuous phase transitions}}, \href{https://doi.org/10.1103/PhysRevB.67.134422}{Phys. Rev. B \textbf{67}, 134422 (2003)}, \href{https://arxiv.org/abs/cond-mat/0107183}{arXiv:cond-mat/0107183}.

\bibitem{ngo2008stacked}
V.~T.~Ngo and H.~T.~Diep, \textcolor{teal}{\emph{Stacked triangular XY antiferromagnets: end of a controversial issue on the phase transition}}, \textcolor{magenta}{J. Appl. Phys. \textbf{103}, 07C712 (2008)}, \href{https://arxiv.org/abs/0711.0296}{arXiv:0711.0296 [cond-mat.stat-mech]}.

\bibitem{ngo2008phase}
V.~T.~Ngo and H.~T.~Diep, \textcolor{teal}{\emph{Phase transition in Heisenberg stacked triangular antiferromagnets: end of a controversy}}, \href{https://doi.org/10.1103/PhysRevE.78.031119}{Phys. Rev. E \textbf{78}, 031119 (2008)}.

\bibitem{delamotte2016functional}
B.~Delamotte, M.~Dudka, D.~Mouhanna, and S.~Yabunaka, \textcolor{teal}{\emph{Functional renormalization group approach to noncollinear magnets}}, \href{https://doi.org/10.1103/PhysRevB.93.064405}{Phys. Rev. B \textbf{93}, 064405 (2016)}, \href{https://arxiv.org/abs/1510.00169}{arXiv:1510.00169 [cond-mat.stat-mech]}.

\bibitem{Yabunaka:2016lpa}
S.~Yabunaka and B.~Delamotte, \textcolor{teal}{\emph{The local potential approach to frustrated antiferromagnets}}, (2016), \href{https://arxiv.org/abs/1604.01916}{arXiv:1604.01916 [cond-mat.stat-mech]}.

\bibitem{Yabunaka:2024gfp}
S.~Yabunaka and B.~Delamotte, \textcolor{teal}{\emph{Global fixed point potential approach to frustrated antiferromagnets}}, (2024), \href{https://arxiv.org/abs/2409.17897}{arXiv:2409.17897 [cond-mat.stat-mech]}.

\bibitem{CalabreseParruccini5loop}
P.~Calabrese and P.~Parruccini, \textcolor{teal}{\emph{Five-loop $\varepsilon$ expansion for $O(n)\times O(m)$ spin models}}, \href{https://doi.org/10.1016/j.nuclphysb.2003.12.002}{Nucl. Phys. B \textbf{679}, 568 (2004)}, \href{https://arxiv.org/abs/cond-mat/0308037}{arXiv:cond-mat/0308037}.

\bibitem{Kompaniets:2019xez}
M.~V.~Kompaniets, A.~Kudlis, and A.~I.~Sokolov, \textcolor{teal}{\emph{Six-loop $\varepsilon$ expansion study of three-dimensional $O(n)\times O(m)$ spin models}}, \href{https://doi.org/10.1016/j.nuclphysb.2019.114874}{Nucl. Phys. B \textbf{950}, 114874 (2020)}, \href{https://arxiv.org/abs/1911.01091}{arXiv:1911.01091 [cond-mat.stat-mech]}.

\bibitem{Sanchez-Villalobos:2024vmd}
C.~A.~S\'anchez-Villalobos, B.~Delamotte, and N.~Wschebor, \textcolor{teal}{\emph{$O(N)\times O(2)$ scalar models: including $\mathcal{O}(\partial^2)$ corrections in the functional renormalization group analysis}}, \href{https://doi.org/10.1103/PhysRevE.111.034104}{Phys. Rev. E \textbf{111}, 034104 (2025)}, \href{https://arxiv.org/abs/2411.02616}{arXiv:2411.02616 [cond-mat.stat-mech]}.

\bibitem{reehorst2025bootstrapping}
M.~Reehorst, S.~Rychkov, B.~Sirois, and B.~C.~van Rees, \textcolor{teal}{\emph{Bootstrapping frustrated magnets: the fate of the chiral $O(N)\times O(2)$ universality class}}, \textcolor{magenta}{SciPost Phys. \textbf{18}, 060 (2025)}, \href{https://arxiv.org/abs/2405.19411}{arXiv:2405.19411 [hep-th]}.

\bibitem{Ribeca:2026ukq}
P.~Ribeca,
\textcolor{teal}{\emph{Ten-loop fixed-dimension renormalization-group functions of three-dimensional
$\phi^4$ theories with $O(N)$, cubic, $O(n)\times O(m)$ and $U(n)\times U(m)$
symmetry from distributed GPU-accelerated parametric integration}}, (2026),
\href{https://arxiv.org/abs/2610.39307v2}{arXiv:2610.39307v2 [hep-th]}.

\bibitem{Delamotte:2008fp}
B.~Delamotte, Yu.~Holovatch, D.~Ivaneyko, D.~Mouhanna, and M.~Tissier, \textcolor{teal}{\emph{Fixed points in frustrated magnets revisited}}, \textcolor{magenta}{J. Stat. Mech. (2008) P03014}, \href{https://arxiv.org/abs/0803.4400}{arXiv:0803.4400 [cond-mat.stat-mech]}.

\bibitem{Delamotte:2010fd}
B.~Delamotte, M.~Dudka, Yu.~Holovatch, and D.~Mouhanna, \textcolor{teal}{\emph{About the relevance of the fixed dimension perturbative approach to frustrated magnets in two and three dimensions}}, \href{https://doi.org/10.1103/PhysRevB.82.104432}{Phys. Rev. B \textbf{82}, 104432 (2010)}, \href{https://arxiv.org/abs/1009.1492}{arXiv:1009.1492 [cond-mat.stat-mech]}.

\bibitem{Delamotte:2010cmp}
B.~Delamotte, M.~Dudka, Yu.~Holovatch, and D.~Mouhanna, \textcolor{teal}{\emph{Analysis of the 3d massive renormalization group perturbative expansions: a delicate case}}, \textcolor{magenta}{Condens. Matter Phys. \textbf{13}, 43703 (2010)}, \href{https://arxiv.org/abs/1012.3739}{arXiv:1012.3739 [cond-mat.stat-mech]}.

\bibitem{Henriksson:2020fqi}
J.~Henriksson, S.~R.~Kousvos, and A.~Stergiou, \textcolor{teal}{\emph{Analytic and numerical bootstrap of CFTs with $O(m)\times O(n)$ global symmetry in 3D}}, \href{https://doi.org/10.21468/SciPostPhys.9.3.035}{SciPost Phys. \textbf{9}, 035 (2020)}, \href{https://arxiv.org/abs/2004.14388}{arXiv:2004.14388 [hep-th]}.

\bibitem{BerettaCodelloRethinking}
P.~Beretta and A.~Codello, \textcolor{teal}{\emph{Rethinking dimensional regularization in critical phenomena}}, \textcolor{magenta}{Europhys. Lett., in press (2026)}, \href{https://arxiv.org/abs/2604.25103}{arXiv:2604.25103 [hep-th]}.

\bibitem{BerettaCodelloON}
P.~Beretta and A.~Codello, \textcolor{teal}{\emph{Functional dimensional regularization for $O(N)$ models}}, (2026), \href{https://arxiv.org/abs/2604.26207}{arXiv:2604.26207 [hep-th]}.

\bibitem{Beretta:2026fna}
P.~Beretta, C.~A.~S\'anchez-Villalobos, and A.~Codello,
\textcolor{teal}{\emph{Functional Dimensional Regularization for the Lee-Yang model}}, (2026),
\href{https://arxiv.org/abs/2611.03318}{arXiv:2611.03318 [hep-th]}.

\bibitem{PrivateComunications}
B.~Delamotte and N.~Wschebor, private communication.

\bibitem{balog2019convergence}
I.~Balog, H.~Chat\'e, B.~Delamotte, M.~Marohni\'c, and N.~Wschebor, \textcolor{teal}{\emph{Convergence of nonperturbative approximations to the renormalization group}}, \href{https://doi.org/10.1103/PhysRevLett.123.240604}{Phys. Rev. Lett. \textbf{123}, 240604 (2019)}.

\bibitem{PRVlargeN}
A.~Pelissetto, P.~Rossi, and E.~Vicari, \textcolor{teal}{\emph{Large-$n$ critical behavior of $O(n)\times O(m)$ spin models}}, \href{https://doi.org/10.1016/S0550-3213(01)00223-1}{Nucl. Phys. B \textbf{607}, 605 (2001)}, \href{https://arxiv.org/abs/hep-th/0104024}{arXiv:hep-th/0104024}.

\bibitem{Gracey:2002nb}
J.~A.~Gracey, \textcolor{teal}{\emph{Critical exponent $\omega$ at $O(1/N)$ in $O(N)\times O(m)$ spin models}}, \href{https://doi.org/10.1016/S0550-3213(02)00818-0}{Nucl. Phys. B \textbf{644}, 433 (2002)}.

\bibitem{Gracey:2017six}
J.~A.~Gracey and R.~M.~Simms, \textcolor{teal}{\emph{Six-dimensional Landau-Ginzburg-Wilson theory}}, \href{https://doi.org/10.1103/PhysRevD.95.025029}{Phys. Rev. D \textbf{95}, 025029 (2017)}.

\end{thebibliography}
\end{document}